\documentclass[aps,pra,
superscriptaddress,
floatfix,footinbib,longbibliography,twocolumn
]{revtex4-2}

\usepackage{epsfig}
\usepackage{graphicx}
\usepackage{dcolumn}
\usepackage{bm}
\usepackage{mathrsfs}
\usepackage{float}
\usepackage{amsmath,amssymb}
\usepackage{bbold}
\usepackage{placeins}
\usepackage{xcolor}
\usepackage{epstopdf}
\usepackage{subfigure}
\usepackage{footmisc}
\usepackage{multirow}
\usepackage{booktabs}
\usepackage{diagbox}
\usepackage{footnote}
\usepackage{mathtools}
\usepackage{braket}
\usepackage{makecell}
\usepackage{soul}
\usepackage{dsfont}
\usepackage{enumitem}
\usepackage[colorlinks=true,pdfborder=001,linkcolor=blue,anchorcolor=blue,citecolor=blue,urlcolor=blue]{hyperref}

\begin{document}

\title{Quantum chaos in spin chains with local and long-range dissipation}

\author{Chi Chen}
\affiliation{School of Physics and Astronomy, Yunnan Key Laboratory for Quantum Information, Yunnan University, Kunming 650091, People's Republic of China}

\author{Long Xiong}
\affiliation{School of Physics and Astronomy, Yunnan Key Laboratory for Quantum Information, Yunnan University, Kunming 650091, People's Republic of China}

\author{Xiansong Xu}
\email{xu\_xiansong@sicnu.edu.cn}
\affiliation{College of Physics and Electronic Engineering, and Center for Computational Sciences, Sichuan Normal University, Chengdu 610068, Sichuan, China}
\affiliation{School of Science, Xihua University, Chengdu 610039, Sichuan, China}
\affiliation{Key Laboratory of Micro-Nano Optoelectronic Materials and Devices, Sichuan Normal University, Chengdu 610101, Sichuan, China}

\author{Dingzu Wang}
\email{dingzu\textunderscore wang@sutd.edu.sg}
\affiliation{Science, Mathematics and Technology Cluster, Singapore University of Technology and Design, 8 Somapah Road, 487372 Singapore}
\affiliation{Centre for Quantum Technologies, National University of Singapore, 117543 Singapore}

\author{Lei-Lei Nian}
\email{llnian@hust.edu.cn}
\affiliation{School of Physics and Astronomy, Yunnan Key Laboratory for Quantum Information, Yunnan University, Kunming 650091, People's Republic of China}

\date{\today}

\begin{abstract}

We study how the spatial organization of dissipative channels generates and controls dissipative quantum chaos in open spin chains. Using the spectral statistics of the Liouvillian as the diagnostic, the dissipator is taken to be specified by a Kossakowski matrix that admits a channel representation. We analyze the Liouvillian in the Pauli-string basis and show that the statistics are governed by a competition between the degenerate diagonal structure generated by the dissipator and off-diagonal coupling that hybridizes the degenerate blocks. Starting from the independent limit in the mixed-field Ising model, where off-diagonal elements vanish, we show that dissipation drives the Liouvillian spectrum from Poisson into the GinUE regime. Single-site damping, a local channel in the independent limit, provides a controlled setting to reveal the role of spatial reflection symmetry and shares the diagonal structure of pumping. Adding a single-site pump to a damping background thus probes the symmetry-induced transient dip of spectral statistics. For correlated nonlocal losses with a finite power-law decay, the spectral statistics remain GinUE. However, a GinUE-Poisson crossover emerges in the all-to-all limit, providing a Poisson-like background that reveals the symmetry-robust absence of strong spectral correlations. Tests across an integrable Ising chain and XXZ, XY, and XYZ chains confirm the generality of this dissipation mechanism. These findings provide a tunable route to control dissipative quantum chaos by spatially engineering the range and symmetry of dissipation. 

\end{abstract}

\maketitle

\section{Introduction}

Quantum chaos, born of the search for a quantum counterpart to classical chaos, is now a central subject in many-body quantum physics \cite{CasatiChirikov1995,SinhaSinha2024,GubinSantos2012,HaakeHaake2010,DAlessioRigol2016,BraunBraun2001,SaDenisov2026}; spectral statistics serve as its practical diagnostic. For isolated quantum systems, the Bohigas-Giannoni-Schmit (BGS) conjecture asserts that the spectral fluctuations of chaotic dynamics are universally described by random-matrix theory (RMT) \cite{DysonDyson1962,DysonDyson1962a,DysonDyson1962b,CasatiChirikov1995,KosProsen2018}, whereas integrable dynamics yield Poisson statistics. Realistic quantum systems, however, are inevitably coupled to the environment. Under the Markovian approximation, their dynamics is generated by a Liouvillian with a complex spectrum. The Grobe-Haake-Sommers framework extends the random-matrix description to such open systems: Ginibre unitary ensemble (GinUE) statistics are commonly associated with dissipative quantum chaos (DQC), while two-dimensional Poisson statistics provide a reference for uncorrelated spectra \cite{GuhrWeidenmuller1998,AkemannProsen2019,HamazakiUeda2020,HaakeHaake2010}. Although a complete definition of DQC remains under active discussion \cite{SaDenisov2026}, GinUE versus Poisson spectral statistics constitutes the standard operational criterion. It can be probed using diagnostics without unfolding, such as the complex spacing ratio (CSR) \cite{SaProsen2020b} and the dissipative spectral form factor \cite{LiChan2021,LiChan2024}, together with a systematic classification of Liouvillian universality classes \cite{KawabataSato2019,HamazakiUeda2020}.

In ensembles of random Lindblad operators, Liouvillian statistics are controlled by the effective dissipation strength. The complex spectrum exhibits a universal lemon-shaped support, whose density, gap, and steady-state statistics scale with this strength. For random $n$-local jump operators, the relaxation hierarchy is organized by the Pauli weight \cite{WangLuitz2020,ChirameBurnell2026}. Increasing the dissipative coupling can drive the Liouvillian from Poisson to GinUE statistics \cite{DenisovZyczkowski2019,SaProsen2020a,YangDelCampo2024}. The same picture emerges beyond random ensembles. In boundary-driven chains, a standard setting for DQC, local dissipation breaks the integrable structures underlying exact solutions \cite{LingenfelterClerk2024,ProsenProsen2011,ZunkovicProsen2010,YaoClerk2025}; in clean spin chains, dephasing and weak dissipation can also induce chaotic spectral statistics \cite{RoccatiChenu2024,WangPoletti2026}. Across these settings, dissipation strength acts as an important control parameter, while the spatial structure of dissipation, including its symmetry, locality, and range, has received comparatively little attention in the context of quantum chaos.

In parallel, nonlocal losses have been engineered in superconducting quantum circuits \cite{ShahMirhosseini2024,ChenYu2025}, and they underlie a variety of phenomena, including the non-Hermitian skin effect arising from interference induced by chiral coupling \cite{DengFlebus2022,HagaUeda2021}, Anderson localization and steady-state localization driven by long-range losses \cite{RoyGong2025,YusipovIvanchenko2017,AlbornozPal2024,MarcantoniGarrahan2022}, and changes in the universality class of dissipative phase transitions \cite{CoppoFelicetti2026}. These studies, however, address steady states, criticality, or topology rather than spectral statistics. It is not clear a priori whether long-range dissipation suppresses, preserves, or modifies chaotic statistics. The analogy with isolated systems suggests that these outcomes are all possible, since the range of interactions can control ergodicity, with long-range coupling stabilizing many-body localization (MBL) even in clean non-Hermitian chains \cite{WangZhong2026,ZakrzewskiZakrzewski2026}, while Lindbladian MBL shows localization and dissipative chaos competing as disorder varies \cite{HamazakiNakagawa2022}. Open systems are further complicated by the nonlocal hybridization generated by the jump operators themselves. In particular, the many-body skin effect can coexist with random-matrix statistics \cite{HamanakaKawabata2025,HagaUeda2021}, so Liouvillian spectral statistics cannot be inferred from the range of the losses alone.

\begin{figure}[t]
\centering
\includegraphics[width=\columnwidth]{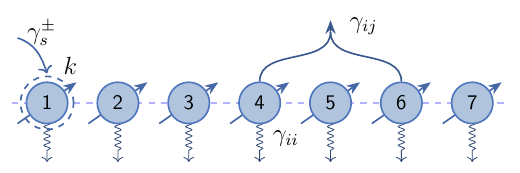}
\caption{Schematic of a pump-dissipative spin chain with $i,j,k=1,\dots,N$; see text for details.}
\label{fig:scheme}
\end{figure}

Motivated by the foregoing, a key question arises: how does the spatial organization of dissipation, including its locality, correlation range, and symmetry, modify the spectral statistics of the Liouvillian? 
To address this, we formulate a unified channel representation of the dissipator in spin-$1/2$ chains and establish an analytical framework in the Pauli-string basis to explain how spatial structure of dissipation governs Liouvillian spectral statistics. By analyzing the structure of the Liouvillian we identify a competition picture between the diagonal gaps generated by local dissipators and the off-diagonal coupling that hybridizes the corresponding blocks. Using this mechanism, we account for (i) dissipation-induced chaotic signature in the independent limit, (ii) symmetry-controlled spectral statistics when single-site pumping is applied on backgrounds, (iii) the robustness of GinUE-like statistics under correlated nonlocal losses and the emergence of a GinUE-Poisson crossover in the all-to-all limit. We further confirm the generality of the dissipation mechanism across additional spin models.

The paper is organized as follows. Section~\ref{sec:model} introduces the model Hamiltonian, the dissipative-channel representation, followed by the spectral diagnostics and symmetry analysis. Section~\ref{sec:pauli} presents the analysis based on the Pauli strings, and presents the competition picture. Section~\ref{sec:results} examines 
the spectral statistics from the independent limit, correlated nonlocal losses, to the collective limit. Section~\ref{sec:symmetry} examines the symmetry-controlled statistics produced by single-site pumping on backgrounds. Finally, Sec.~\ref{sec:generality} tests the generality of the dissipation mechanism in other spin models and we conclude with a summary and outlook in Sec.~\ref{sec:conclusion}. 

\section{Model, dissipative channels, and diagnostics}
\label{sec:model}

\subsection{Spin chain and dissipative-channel representation}
\label{sec:cases}

We first consider the one-dimensional mixed-field Ising chain with open boundary conditions \cite{CamargoNishida2024,KarthikArul2007,McCoyMaillard2012,GaoWu2025,DuttaDivakaran2010},
\begin{align}
    H=-J\sum_{i=1}^{N-1}\sigma_i^z\sigma_{i+1}^z
        -h_x\sum_{i=1}^{N}\sigma_i^x
        -h_z\sum_{i=1}^{N}\sigma_i^z,
\label{eq:ising}
\end{align}
where $N$ is the number of spins and $\sigma_i^\alpha$ ($\alpha=x,y,z$) are Pauli operators acting on site $i$. At $h_z=0$, the model maps to free fermions through the Jordan-Wigner transformation and is integrable, whereas a nonzero longitudinal field breaks integrability. Unless stated otherwise, we set $J=-1$ ($\hbar=1$), $N=7$, and use $(h_x,h_z)=(-1.5,-0.5)$ for the chaotic Hamiltonian regime and $(-1.5,-0.01)$ for the integrable regime. The small but nonzero $h_z$ lifts trivial degeneracies which would otherwise distort the Poisson statistics. Several other spin models, such as the XXZ, XY, and XYZ models, are examined in Sec.~\ref{sec:generality}. 

When the spin chain is coupled to a Markovian environment, the reduced density matrix $\rho$ evolves under the Lindblad master equation \cite{BreuerPetruccione2002,HasenohrlCaro2023,GoriniSudarshan1976},
\begin{align}
    \dot\rho&=\mathcal L[\rho]=-i[H,\rho]+\mathcal D[\rho],\\
    \mathcal D[\rho]&=\sum_{i,j=1}^{N}K_{ij}
        \left(L_i\rho L_j^\dagger-\frac12\{L_i^\dagger L_j,\rho\}\right),
\label{eq:lindblad}
\end{align}
with the superoperator $\mathcal{L}$, the local lowering operators $L_i=\sigma_i^-$, and 
the positive-semidefinite, real symmetric Kossakowski matrix
\begin{align}
    K_{ij}=\begin{cases}
        \gamma_{ii}\quad&i=j,\\[2pt]
        \gamma_{ij}/r^{\alpha+d}\quad&i\ne j.
    \end{cases}
\label{eq:kossakowski}
\end{align}
Here $\gamma_{ii}$ is the uniform local damping rate, $\gamma_{ij}/r^{\alpha+d}$ sets the power-law nonlocal loss strength, $r=|i-j|$ is the inter-site distance, and $d=1$ is the spatial dimension. Such nonlocal losses can be realized in cavity QED platforms \cite{MarinoMarino2022}. With $K$ as defined above, it can be diagonalized as $K=U\Lambda U^T$, yielding the canonical dissipative-channel representation,
\begin{align}
    \mathcal D[\rho]&=\sum_{\mu=1}^{N}\lambda_\mu
        \left(L_\mu\rho L_\mu^\dagger-\frac12\{L_\mu^\dagger L_\mu,\rho\}\right),\\
    L_\mu&=\sum_{i=1}^{N}e_{\mu i}\sigma_i^-,
\label{eq:channels}
\end{align}
where $\lambda_\mu$ and $e_{\mu i}$ are, respectively, the eigenvalue and the $i$-th component of its corresponding eigenvector of $K$. Each $L_\mu$ defines one dissipative channel. This representation organizes the dissipative regimes studied below:
\begin{enumerate}[label=\arabic*.]
    \item \emph{Independent limit} ($\gamma_{ii}>0$, $\gamma_{ij}=0$): $K=\gamma_{ii} I$, yielding $N$ degenerate independent channels of equal strength $\gamma_{ii}$; the dissipator then reduces to uniform damping.

    \item \emph{One local channel of case 1}: single-site damping is one independent-limit channel, with damping and pumping sharing the same diagonal degeneracy structure (Sec.~\ref{sec:pauli}). Activating a single-site damping or pumping channel $\sqrt{\gamma_{\text{s}}^{\pm}}\,\sigma_k^\pm$ at site $k$, either alone or superimposed on a dissipative background, probes both single-channel physics and the effect of spatial symmetry. Limiting case 1 provides a uniform background for this probe.

    \item \emph{Correlated nonlocal losses} ($\gamma_{ii}>0$, $\gamma_{ij}>0$, $\alpha+d\ge 0$): off-diagonal entries of $K$ hybridize the local channels into spatially extended eigenchannels with a spectrum $\{\lambda_\mu\}$. 

    \item \emph{Collective limit of case 3} ($\gamma_{ii}>0$, $\gamma_{ij}=\gamma_{ii}$, $\alpha+d=0$): for the all-to-all limit ($\alpha+d=0$), $K$ has rank $1$ when $\gamma_{ij}=\gamma_{ii}$, collapsing all $N$ channels into a collective operator $L=\sum_i\sigma_i^-$ with rate $\gamma_{ii}$. As in case 2, pumping-mediated symmetry effects on the spectrum can also be examined against this limiting background.
\end{enumerate}

Thus, the channel representation provides a unified perspective on the physical settings of dissipation for studying its spatial structure. Hereinafter, the local and nonlocal damping strengths are set as $\gamma_{ii}=\gamma_{\text{l}}$ and $\gamma_{ij}=\gamma_{\text{nl}}$, respectively.
For sufficiently weak $\gamma_{\text{l}}$ and $\gamma_{\text{nl}}$, the Hamiltonian contribution is dominant, whereas increasing dissipation drives the system into a dissipator-dominated regime. Unless specified otherwise, we set the nearest-neighbor coupling strength to $J=-1$ ($\hbar=1$) and the number of spins to $N=7$. A schematic of the pump-dissipation model is shown in Fig.~\ref{fig:scheme}, where $i,j$ label the sites coupled by nonlocal losses and $k$ labels the single damping or pumping site. 

\subsection{Vectorization, spectral diagnostics, and symmetries}
Technically, we first cast the Lindblad superoperator $\mathcal{L}$ into vectorized form.
In Liouville space, vectorization maps $\rho\mapsto|\rho\rangle\rangle$ and the superoperator $\mathcal{L}$ to a matrix Liouvillian $\mathbb{L}$ acting on $|\rho\rangle\rangle$ \cite{MingantiNori2019}. In the ladder representation $|\rho\rangle\rangle=|m,n\rangle\rangle$ \cite{WangPoletti2026}, the Hamiltonian and no-jump terms act separately on the two legs, whereas the recycling terms couple the two legs. This distinction is used in the Pauli-string and collective spin analyses below.

As the criterion of chaotic signature, we use the following complementary spectral diagnostics. For isolated Hamiltonians, we compute the mean level spacing ratios (LSR) $\langle r\rangle$. For the Liouvillian spectral statistics, we use the complex spacing ratio (CSR), which does not require spectral unfolding \cite{SaProsen2020b}:
\begin{align}
    z_n = \frac{\lambda_n^{\mathrm{NN}} - \lambda_n}
        {\lambda_n^{\mathrm{NNN}} - \lambda_n},
\end{align}
where $\lambda_n^{\mathrm{NN}}$ and $\lambda_n^{\mathrm{NNN}}$ denote the nearest and next-nearest neighbors of eigenvalue $\lambda_n$ respectively, and by definition all $z_n$ lie inside the unit circle. Quantitatively for an integrable spectrum, the CSR distribution is expected to be uniform, while for the case of chaotic spectrum, level repulsion manifests as a suppression of the probability density at small radii and small angles. To quantify this, the statistical quantities $\langle|z|\rangle$ and $-\langle\cos\theta\rangle$, with $\theta = \arg(z)$ are used to identify the chaotic regime, where the two-dimensional Poisson statistics gives $\langle|z|\rangle=2/3$ and $-\langle\cos\theta\rangle=0$. Note that the chaotic theoretical values of the statistical quantities are the asymptotic values of GinUE in the $N\rightarrow\infty$ limit, while finite-size systems are well described by Toric Unitary Ensemble (TUE) \cite{SaProsen2020b, DusaWettig2022, AkemannProsen2019}. We mark the values expected for the TUE at matrix size $5$ in the tick labels of all figures ($\langle|z|\rangle \approx 0.7315$ and $-\langle\cos\theta\rangle \approx 0.1938$).

As a supplementary verification of the chaotic spectral statistics, we use the unfolded nearest-neighbor spacing distribution $P(s)$, with $s_n=|\lambda_n^{\rm NN}-\lambda_n|$ \cite{AkemannProsen2019}. We also consider the connected DSFF \cite{LiChan2021,LiChan2024},
\begin{align}
    Z(\tau)&=\sum_n             
        e^{i\vec{\lambda}_n\cdot\vec{\tau}},\\
    K_{\rm c}(\tau)&=\langle|Z(\tau)|^2\rangle-|\langle 
        Z(\tau)\rangle|^2,
\label{eq:dsff}
\end{align}
where $\vec{\lambda}_n=(x_n,y_n)$ and $\vec{\tau}=(T,S)=|\tau|e^{i\varphi}$. We average over a small angular window and normalize by the plateau $K_{\rm c}(\infty)$. A chaotic spectrum exhibits the characteristic ``dip-ramp-plateau'' behavior, while for an integrable system the DSFF remains at a plateau except for a region near the origin of complex time. 

Accurate spectral statistics require resolving the Liouvillian symmetries and carrying out the analysis within each degenerate subspace \cite{SaProsen2020b,SaDenisov2026,bucaProsen2012}. Below, the symmetry properties of the systems studied here are summarized.
The Hamiltonian in Eq.~(\ref{eq:ising}) possesses the spatial reflection symmetry $P_x$, i.e., $[H,P_x]=0$, while at the Liouvillian level, the symmetries include weak and strong symmetries. Case 1 of Sec.~\ref{sec:cases} has uniform dissipation that preserves the weak reflection symmetry, $[\mathbb{L},\mathcal{P}_w]=0$ with $\mathcal{P}_w\ket{m,n}\rangle=\ket{P_x m, P_x n}\rangle$.
Case 2 of Sec.~\ref{sec:cases} introduces single-site damping or pumping and, except on a uniform damping background where only the weak symmetry $\mathcal{P}_w$ is preserved, exhibits a strong reflection symmetry, $[\mathbb{L},\mathcal{P}_s]=0$, with $\mathcal{P}_s\ket{m,n}\rangle=\ket{P_x m,n}\rangle$ when the jump operator acts on the central site (for odd $N$); whereas acting at a generic site breaks both symmetries in all cases. 
Case 3 of Sec.~\ref{sec:cases} introduces correlated nonlocal losses while preserving the $\mathcal{P}_w$ symmetry in all cases, since $\gamma_{\text{nl}}/r^{\alpha+d}$ depends only on the relative distance between sites. Note that in case 4 of Sec.~\ref{sec:cases}, for $\alpha+d=0$, a strong reflection symmetry $\mathcal{P}_s$ emerges at $\gamma_{\text{nl}}=\gamma_{\text{l}}$.

Throughout, for Hamiltonians and Liouvillians that possess reflection symmetry, we restrict the analysis to the $P_x = +1$ subspace for weak reflection symmetry and $(P_x,P_x)=(+1,+1)$ for strong reflection symmetry. Table~\ref{tab:roadmap} systematically summarizes the dissipative regimes, analyses, and numerical results.

To generalize the dissipation mechanism, the spin models in Sec.~\ref{sec:generality} are chosen to break the $U(1)$ symmetry, avoiding spectral separability: when the Hamiltonian possesses $U(1)$ symmetry such as XXZ chain, uniform dissipation can lead to the spectral separability, which results in Poisson statistics of the Liouvillian \cite{WangPoletti2026}. All models preserve the $P_x$ symmetry for isolated systems and, under the same dissipation settings as the mixed-field Ising model, the corresponding $\mathcal{P}_w$ or $\mathcal{P}_s$ symmetry for open systems. 

\begin{table*}[t]
\centering
\small
\caption{Summary of the dissipative regimes investigated in this work. The table lists the channel structure, preserved Liouvillian symmetry, relevant diagonal spacing, and observed spectral statistics as the parameters are varied. For the single-site row, the channel structure is for $\sigma_k^-$ only. For correlated nonlocal losses, rank $N$ applies to the all-to-all correlation ($\alpha+d>0,j\in[1,N]$), while the channel number for truncated couplings depends on the truncation range. At the collective limit ($\alpha+d=0$, $\gamma_{\text{nl}}=\gamma_{\text{l}}=2.0$), $K$ has rank one, and the preserved strong reflection symmetry $\mathcal{P}_s$ renders the $(n_I-n_z)$ labels no longer applicable. ``C'' and ``G'' denote central and generic sites, respectively.}
\label{tab:roadmap}
\setlength{\tabcolsep}{3pt}
\resizebox{\textwidth}{!}{%
\renewcommand{\arraystretch}{1.25}
\begin{tabular}{llllll}
\toprule
Regime & Channel structure & Symmetry & Diagonal spacing & Spectral statistics & Location\\
\midrule

\makecell[l]{Independent limit}
    & Rank $N$, $\lambda_\mu=\gamma_{\text{l}}$
    & $\mathcal{P}_w$
    & $\gamma_{\text{l}}/2$
    & Poisson $\to$ GinUE
    & Sec.~\ref{sec:independent}, Fig.~\ref{fig:uniform_damp}\\[2pt]

\makecell[l]{Single-site $\sigma_k^\pm$}
    & Rank 1 ($\sigma_k^-$) 
    & $\mathcal{P}_s$ (C) 
    & $\gamma_{\text{s}}^{\pm}/2$
    & C, G: Poisson $\to$ GinUE
    & Sec.~\ref{sec:independent}, Figs.~\ref{fig:single_damp}, \ref{fig:single_pump}, and \ref{fig:LSR+DSFF}\\[2pt]

\makecell[l]{Correlated losses}
    & Rank $N$ (all-to-all) 
    & $\mathcal{P}_w$
    & $\gamma_{\text{l}}/2$
    & \makecell[l]{
        GinUE ($\alpha+d>0$)\\
        GinUE $\to$ Poisson ($\alpha+d=0$)
      }
    & \makecell[l]{
        Sec.~\ref{sec:finite-nonlocal}, Fig.~\ref{fig:nonlocal_decay}\\
        Sec.~\ref{sec:collective}, Fig.~\ref{fig:all-to-all_nodecay}
    }\\[2pt]
\addlinespace[3pt]

\makecell[l]{Collective limit}
    & Rank 1, $\lambda_1=\gamma_{\text{l}} N$
    & $\mathcal{P}_s$
    & —— 
    & Poisson
    & Sec.~\ref{sec:collective}, Fig.~\ref{fig:all-to-all_nodecay}\\[2pt]

\bottomrule
\end{tabular}%
}
\end{table*}

\section{Pauli-string structure and the competition picture}
\label{sec:pauli}

{Table~\ref{tab:roadmap} summarizes the structure analysis that follows. To identify the chaotic mechanism underlying these spectral statistics, we analyze the Liouvillian in the Pauli-string basis.}
We then introduce the normalized Pauli strings:
\begin{align}
    S_{\mathbf{n}}=\frac{1}{\sqrt{c}}\bigotimes_{i=1}^{N}\sigma_{n_i},
\label{eq:paulistring}
\end{align}
where $\mathbf{n}=(n_1,\dots,n_N)$ with $n_i\in\{x,y,z,I\}$ and $c=2^N$ is the normalization factor. They form an orthonormal basis of the Hilbert-Schmidt operator space, i.e., the Liouville space~\cite{KitaevVyalyi2002,WangLuitz2020}. In this space, the Lindblad superoperator is represented using the inner product $(A,B)=\operatorname{Tr}[A^{\dagger}B]$. We can decompose the Liouvillian as $\mathbb{L}=\mathbb H+\mathbb{L}^0+\mathbb{L}^1$, where $\mathbb{L}^0$ contains the local dissipation terms ($i=j$) and $\mathbb{L}^1$ collects the nonlocal terms ($i\ne j$). 

\subsection{Diagonal structure and off-diagonal coupling}

We first clarify the role of the Hamiltonian. Its level repulsion along the real axis is obscured in the complex plane, and our model breaks $U(1)$ symmetry, thereby excluding spectral separability. Consequently, the chaotic or integrable statistics of the Liouvillian are not directly inherited from the Hamiltonian.
We expand the diagonal elements of Hamiltonian $\mathbb{H}_{zz}$ in the Pauli strings: 
\begin{align}
    \operatorname{Tr}\Big[S_{\mathbf{n}}[H, S_{\mathbf{n}}]\Big]
    \longrightarrow\mathbb H_{zz} =0.
\label{eq:hamdiag}
\end{align}
Clearly, for any spin Hamiltonian, the diagonal matrix elements in the Pauli-string basis vanish. Thus, the diagonal structure of the Liouvillian entirely originates from the dissipator, while the Hamiltonian contributes through off-diagonal coupling. 
{We focus on how the dissipator shapes the diagonal structure, while the Hamiltonian enters through the off-diagonal coupling.}
To confirm the dissipator-dominated behavior, we verify that even when the mixed-field Ising model is tuned to its integrable point, strong dissipation still drives the spectrum into the chaotic regime. A systematic verification of this mechanism across different spin models will be presented in Sec.~\ref{sec:generality}. 

In the case 1 of Sec.~\ref{sec:cases}, 
the uniform damping allows the diagonal elements of $\mathbb{L}^0$ to be
\begin{align}
    \mathbb{L}^0_{zz}/\gamma_{\text{l}}
    &=\operatorname{Tr}
        \left[S_{\mathbf{n}}\sum_i\left(\sigma_i^-S_{\mathbf{n}}\sigma_i^+
        -\frac{1}{2}
        \{\sigma_i^+\sigma_i^-,S_{\mathbf{n}}\}
        \right)\right] \nonumber\\
    &=\sum_i \Big(\operatorname{Tr}
        \left[S_{\mathbf{n}}\sigma_i^-S_{\mathbf{n}}
        \sigma_i^+\right]    \nonumber\\
    &\quad -\frac{1}{4}\operatorname{Tr}
        \left[2S_{\mathbf{n}}^{2}+S_{\mathbf{n}}
        \{\sigma_i^z,S_{\mathbf{n}}\}\right]\Big) \nonumber\\
    &=\frac{n_I-n_z}{2}-\frac{N}{2}.
\label{eq:uniform-diag}
\end{align}
Here $n_I$ and $n_z$ denote the numbers of identity and $\sigma^z$ operators in the Pauli strings, respectively. The degenerate diagonal structure of $\mathbb{L}^0_{zz}$ therefore groups Pauli strings into degenerate blocks labeled by $n_I-n_z$, with spacing $\delta_{\rm{diag}}=\gamma_{\text{l}}/2$.

In contrast to uniform damping, the single-site damping in the case 2 of Sec.~\ref{sec:cases} does not generate a global degenerate diagonal structure. Instead, it produces highly degenerate, site-dependent diagonal elements that depend on the Pauli operator at the dissipative site. Using $\frac{1}{2}\operatorname{Tr}[\sigma_{n_k}\sigma_k^-\sigma_{n_k}\sigma_k^+]=-1/2,1/2,0$ for $n_k=z, I, x$ (or $y$), respectively, we obtain:
\begin{align}
    \mathbb{L}^0_{zz}=\begin{cases}
        -\gamma_{\text{s}}^-,&n_k=z,\\
        0,&n_k=I,\\
        -\gamma_{\text{s}}^-/2,&n_k=x,y.
    \end{cases}
\label{eq:single-diag}
\end{align}
The resulting diagonal structure is independent of the site $k$. Notably, the degenerate diagonal structure of the dissipator is identical for $\sigma_i^-$ and $\sigma_i^+$, so damping and pumping should yield numerically similar effects despite their different jump operators.

Next, we consider the diagonal matrix elements generated by the correlated nonlocal part of the dissipator, $\mathcal{D}_{\text{nl}}$, corresponding to the off-diagonal part of the Kossakowski matrix $K$:
\begin{align}
    \mathbb{L}^1_{zz}=\operatorname{Tr}[S_{\mathbf{n}}
        \mathcal{D}_{\rm{nl}}(S_{\mathbf{n}})]=0.
\label{eq:nonlocal-diag}
\end{align}
The diagonal matrix elements vanish in the Pauli-string basis. This follows from $\operatorname{Tr}[\sigma_{n_i}\sigma_i^\pm\sigma_{n_i}]=0$ and holds independently of the site $j$. Hence, for any decay rate and truncation range, nonlocal losses do not directly change the diagonal structure generated by the local damping. Instead, the correlated nonlocal losses act through off-diagonal coupling.

Therefore the diagonal elements of the whole Liouvillian $\mathbb{L}$ of case 3 and 4 in Sec.~\ref{sec:cases} can be written in the same algebraic form as those of uniform damping: 
\begin{align}
    \mathbb{L}_{zz}/\gamma_{\text{l}} 
    &=\frac{n_I-n_z}{2}-\frac{N}{2}.
\label{eq:collective-diag}
\end{align}
This shows that, except for the case of introducing single-site dissipation, all settings considered here share the same diagonal structure. Note that when the Liouvillian satisfies $\mathcal{P}_s$ symmetry, the $(n_I-n_z)$ labels are no longer appropriate. 

Finally we analyze the role of off-diagonal coupling. Assuming $N=1$, the local dissipator $\mathcal{D}_{\text{l}}(\sigma_{n})$ just maps $I$ to $\sigma_z$ and keeps the others,
\begin{align}
    I\rightarrow-\sigma_z, \sigma_z\rightarrow -\sigma_z, \sigma_x\rightarrow -0.5\sigma_x, \sigma_y\rightarrow -0.5\sigma_y.
\end{align}
Thus the off-diagonal elements couple $(n_I,n_z)$ and $(n_I-1,n_z+1)$. Uniform damping applies this local action at every site, coupling each Pauli string between $(n_I,n_z)$ and $(n_I-1,n_z+1)$. A single-site damping induces the corresponding coupling only at the chosen $k$-th site. These off-diagonal elements provide the intra-block and inter-block couplings relevant to the spectral statistics.

\subsection{Competition picture}

The above structure indicates a competition between the diagonal gaps of the dissipator-generated blocks and the off-diagonal coupling. The dissipator generates degenerate diagonal blocks, and off-diagonal elements couple states within and between these blocks—intra-coupling and inter-coupling, respectively. Intra-coupling couples spectral sequences within a block, whereas inter-coupling hybridizes distinct blocks; here we focus on the latter. When the hybridization induced by inter-coupling exceeds the relevant diagonal gaps, distinct spectral sequences overlap and the spectral statistics are dominated by uncorrelated sequences, yielding Poisson statistics. Conversely, when the gaps increase and the inter-coupling weakens or remains invariant, this overlap is suppressed, leading to GinUE statistics.

Within this picture, three qualitative regimes emerge. (i) In the weak-dissipation regime, the diagonal gaps $\delta_{\rm{diag}}$ are small and coupling between sectors can produce substantial overlap. (ii) As dissipation increases into the strong-dissipation regime, the gaps grow while the diagonal blocks remain sufficiently separated to limit overlap, giving GinUE statistics. (iii) In the excessive-overlap regime, further increasing the off-diagonal coupling or effectively narrowing the gaps by introducing sub-blocks produces excessive overlap and drives the statistics toward Poisson statistics. The numerical results below test this picture from the independent to the collective limit and in pump-induced settings.

To characterize the interblock coupling, we examine the spread of the real parts of the eigenvalues of the interblock matrix. By removing all intra-block projections of the corresponding diagonal structure $\mathbb{L}^{\rm{intra}}$ from the full Liouvillian, we compute the spread,
\begin{align}
    \mathbb{L}^{\rm{inter}}&=\mathbb{L}
        -\bigoplus\mathbb{L}^{\rm{intra}},\\
    \Delta&=\operatorname{Re}
        [\lambda_{\max}-\lambda_{\min}],
\label{eq:delta}
\end{align}
{where $\lambda_{\max}$ and $\lambda_{\min}$ are the eigenvalues of $\mathbb{L}^{\rm{inter}}$ with the largest and smallest real parts, respectively. Note that $\Delta$ measures the whole-spectrum overlap and does not distinguish the overlap in individual blocks. We use $\Delta$ only as a qualitative indicator and do not compare it directly with $\delta_{\rm{diag}}$. For the symmetric cases, the computation is performed in the corresponding symmetric subspace. The precise block decomposition used for each setting is specified alongside the numerical results.} 

\section{From independent limit to the collective limit}
\label{sec:results}
In the following, we present numerical results from the independent limit to the collective limit, analyzing the chaos within the competition picture of Sec.~\ref{sec:pauli}.

\subsection{Independent limit and single-site channels}
\label{sec:independent}
\begin{figure}[t]
\centering
\includegraphics[width=\columnwidth]{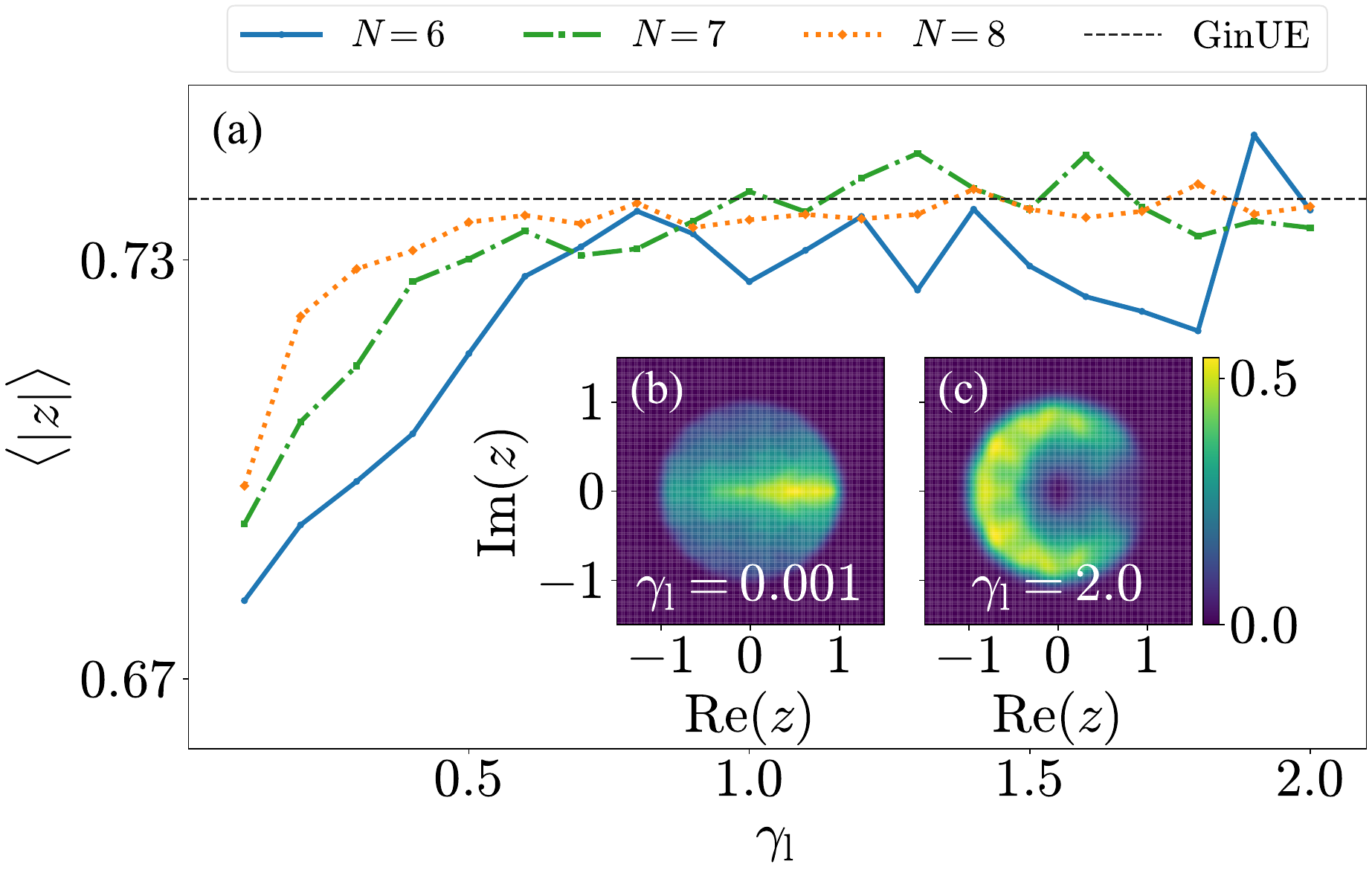}
\caption{(a) $\langle|z|\rangle$ as a function of the damping strength $\gamma_{\text{l}}$ for different system sizes $N$. The horizontal dashed line marks the asymptotic GinUE value. (b) CSR distribution at $\gamma_{\text{l}}=0.001$ and (c) at $\gamma_{\text{l}}=2.0$ with $N=8$, showing the transition from a weakly correlated spectrum to the characteristic GinUE signature with angular and radial suppression.}
\label{fig:uniform_damp}
\end{figure}

We first benchmark the isolated mixed-field Ising
chain. Computing the mean Hamiltonian level spacing ratio $\langle r\rangle$ as the chain length increases from $N=6$ to $N=15$, $\langle r\rangle$ evolves from Poisson values at small $N$ toward the GOE prediction $(r\approx 0.5307)$. Turning on uniform local damping $(\gamma_{\rm l}\neq0, \gamma_{\rm nl}=0)$ realizes the independent limit in case 1 of Sec.~\ref{sec:cases}. We compute $\langle|z|\rangle$ of the Liouvillian spectrum across $\gamma_{\text{l}}\in[0.1,2.0]$ for $N=6,7,8$ (Fig.~\ref{fig:uniform_damp}) and find that it converges toward the GinUE-like statistics, signaling the onset of chaos—a signature absent in such isolated chains. Notably, finite-size fluctuations are present but diminish as $N$ increases. Moreover, the full CSR distributions at $N=8$ clearly display the Poisson-GinUE transition from a weakly correlated spectrum at $\gamma_{\rm l}=0.001$ to radial and angular repulsions at $\gamma_{\rm l}=2.0$ [Figs.~\ref{fig:uniform_damp}(b) and (c)]. Thus, the uniform damping drives the spin chain into the chaotic regime. According to the competition picture in Sec.~\ref{sec:pauli}, increasing $\gamma_{\text{l}}$ increases $\delta_{\rm{diag}}=\gamma_{\text{l}}/2$ and drives the system into the strong-dissipation regime, consistent with the emergence of GinUE-like statistics. Even for the integrable Ising chain, strong uniform damping still yields GinUE-like statistics (Sec.~\ref{sec:generality}), confirming dissipator dominance.

\begin{figure}[t]
\centering
\includegraphics[width=\columnwidth]{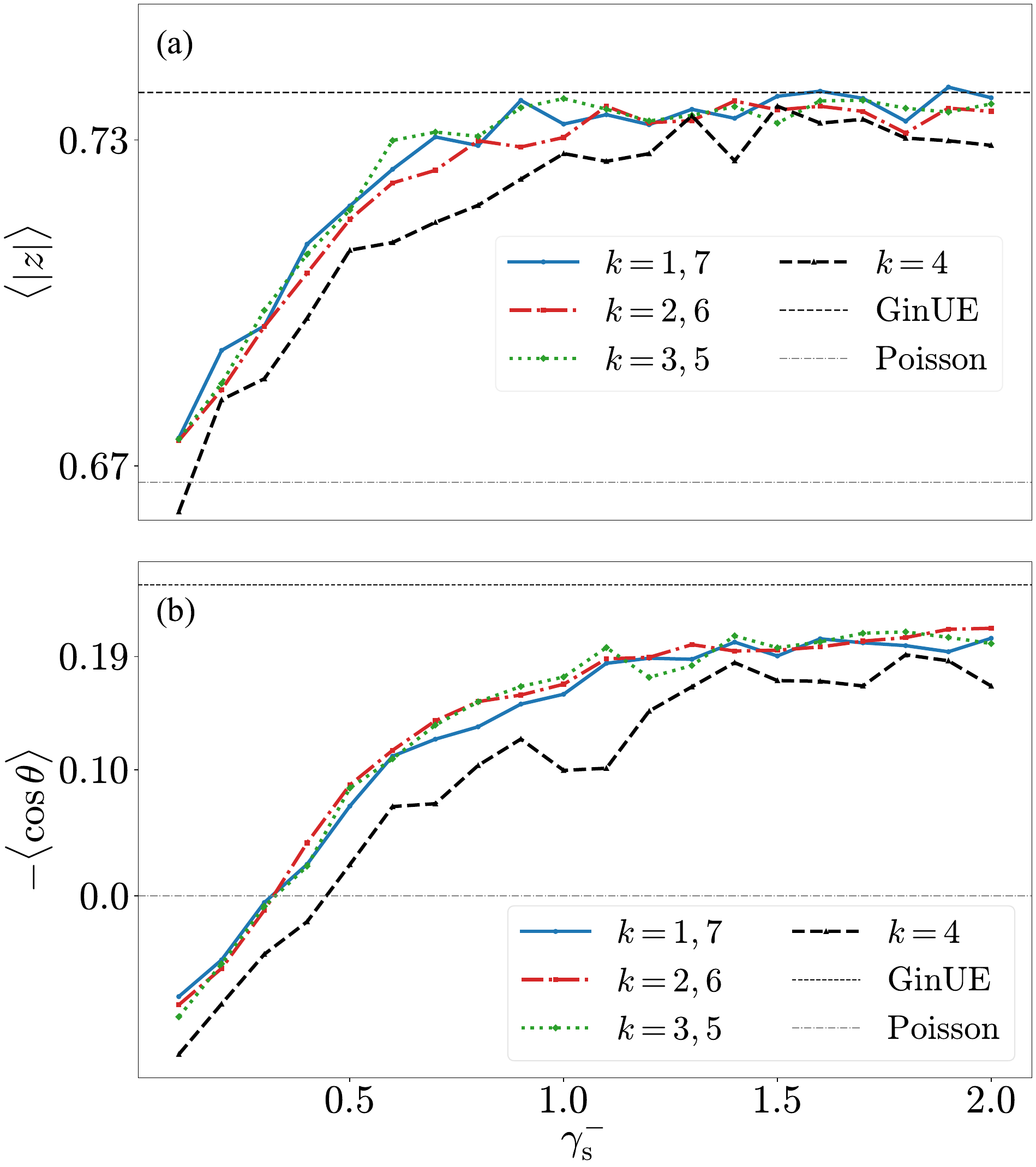}
\caption{(a) $\langle|z|\rangle$ and (b) $-\langle\cos\theta\rangle$ versus the single-site damping strength $\gamma_{\text{s}}^-$ at a generic site and at the central site $k=4$ for $N=7$. Dashed lines mark the asymptotic GinUE values.}
\label{fig:single_damp}
\end{figure}

\begin{figure}[t]
\centering
\includegraphics[width=\columnwidth]{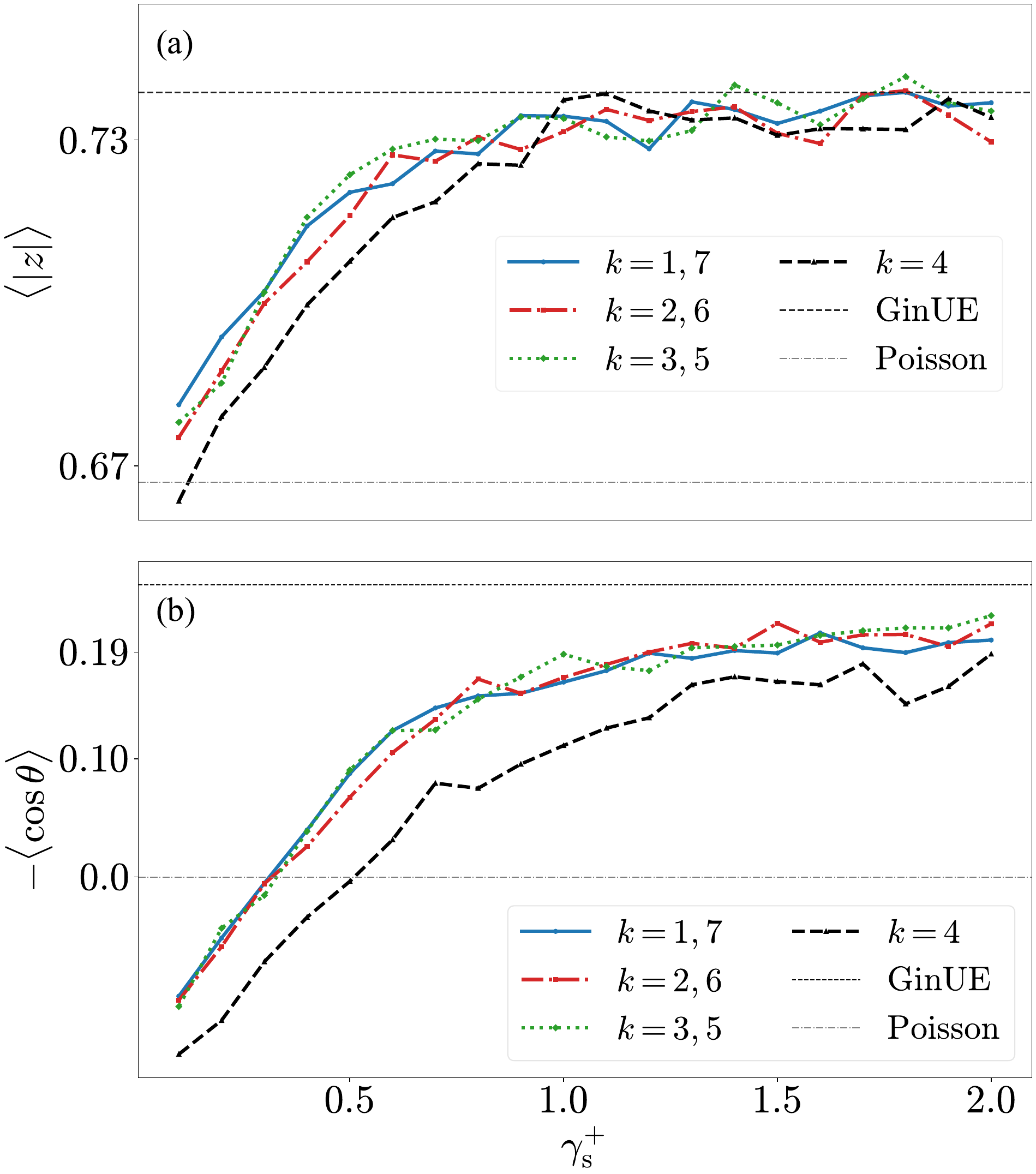}
\caption{(a) $\langle|z|\rangle$ and (b) $-\langle\cos\theta\rangle$ versus the single-site pumping strength $\gamma_{\text{s}}^+$. The statistics approach the GinUE regime, similarly to the single-site damping results in Fig.~\ref{fig:single_damp}.}
\label{fig:single_pump}
\end{figure}

To isolate the role of spatial symmetry, we next consider single-site damping ($\sqrt{\gamma_{\text{s}}^-}\sigma_k^-$) as one channel of the independent limit (case 2 of Sec.~\ref{sec:cases}), and its pumping counterpart ($\sqrt{\gamma_{\text{s}}^+}\sigma_k^+$) that shares the same three-tier degenerate diagonal structure in the Pauli-string basis. Acting at the central site $k=4$ for $N=7$ preserves $\mathcal{P}_s$, whereas acting at a generic off-center site breaks both symmetries. {As shown in Figs.~\ref{fig:single_damp} and \ref{fig:single_pump}, increasing $\gamma_{\text{s}}^-$ and $\gamma_{\text{s}}^+$ drive the spectrum into the GinUE regime, confirming our Pauli-string prediction. Moreover, this behavior holds at both central and generic sites, indicating that it is independent of spatial reflection symmetry.} Applying such a single channel on top of a damping background provides an additional setting to probe the role of spatial symmetry, which we discuss in Sec.~\ref{sec:symmetry}.

\begin{figure*}[t]
\centering
\includegraphics[height=5cm]{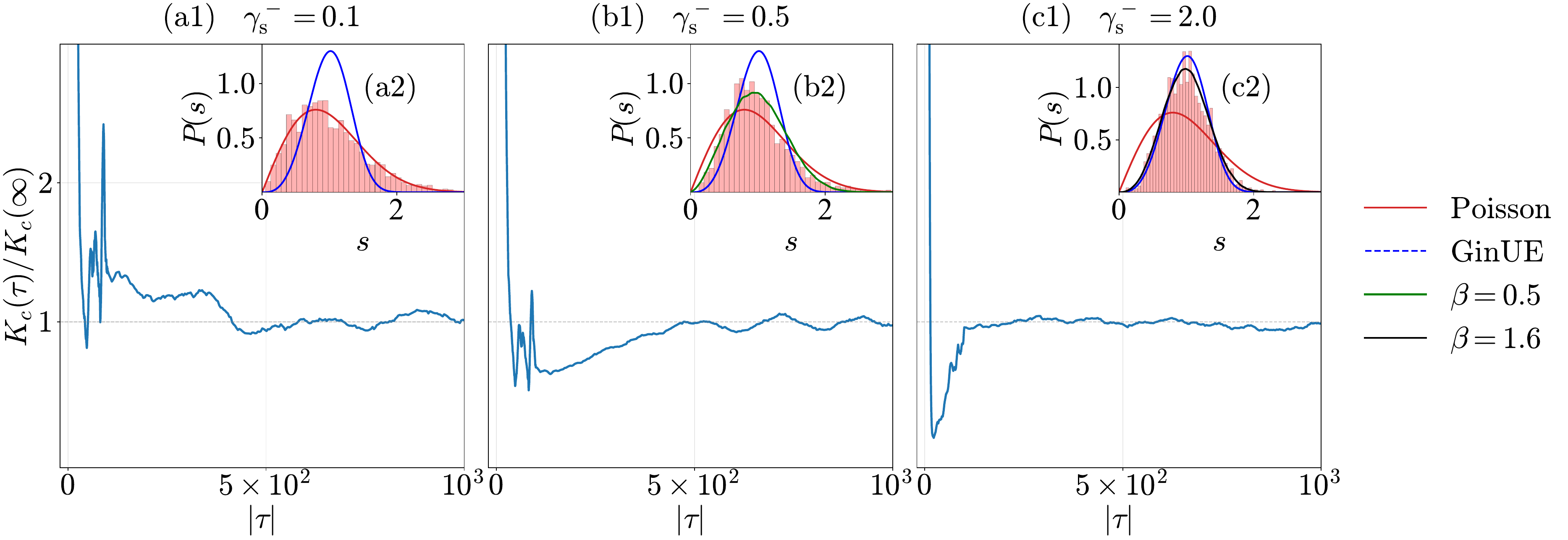}
\caption{Dissipative spectral form factor (DSFF) and level spacing statistics of single-site damping with strength $\gamma_{\text{s}}^- =0.1, 0.5, 2.0$ at $k=4$ (from left to right). Main panels (a1) to (c1): normalized connected DSFF $K_c(\tau)/K_c(\infty)$ versus $|\tau|$, with the DSFF curves smoothed. Insets (a2) to (c2): nearest-neighbor level spacing distribution $P(s)$ of the complex spectrum (red histogram) for the same data, compared with the Poisson distribution and the GinUE ensemble; the colored solid curves show Coulomb-gas references at inverse temperatures $\beta$ quoted in each inset.}
\label{fig:LSR+DSFF}
\end{figure*}

As an independent check of the chaotic signature of spectral statistics, Fig.~\ref{fig:LSR+DSFF} shows the unfolded nearest-neighbor spacing distribution $P(s)$ and the connected DSFF $K_c(\tau)/K_c(\infty)$ for central single-site damping at $\gamma_{\text{s}}^-=0.1,0.5,2.0$. As $\gamma_{\text{s}}^-$ increases, $K_c(\tau)/K_c(\infty)$ develops a clear ``dip-ramp-plateau'' structure and $P(s)$ crosses over from two-dimensional
Poisson-like toward GinUE-like statistics, corroborating the dissipation-induced chaotic signature crossover. 

\subsection{Correlated nonlocal losses}
\label{sec:finite-nonlocal}

We now turn to nonlocal losses on top of a
strong uniform damping background $\gamma_{\text{l}}=2.0$ (case 3 of Sec.~\ref{sec:cases}), varying the nonlocal strength $\gamma_{\text{nl}}$, the power-law exponent $\alpha+d>0$, and the spatial truncation range. Specifically, we test three truncated ranges: (i) nearest-neighbor ($\gamma_{\text{nl}}^{(1)}$) with $j \in [i-1, i+1]$, (ii) next-nearest-neighbor ($\gamma_{\text{nl}}^{(2)}$) with $j \in [i-2, i+2]$, and (iii) next-next-nearest-neighbor ($\gamma_{\text{nl}}^{(3)}$) with $j \in [i-3, i+3]$, alongside the untruncated all-to-all correlation $j\in[1,N]$. 

\begin{figure}[H]
\centering
\includegraphics[width=\columnwidth]{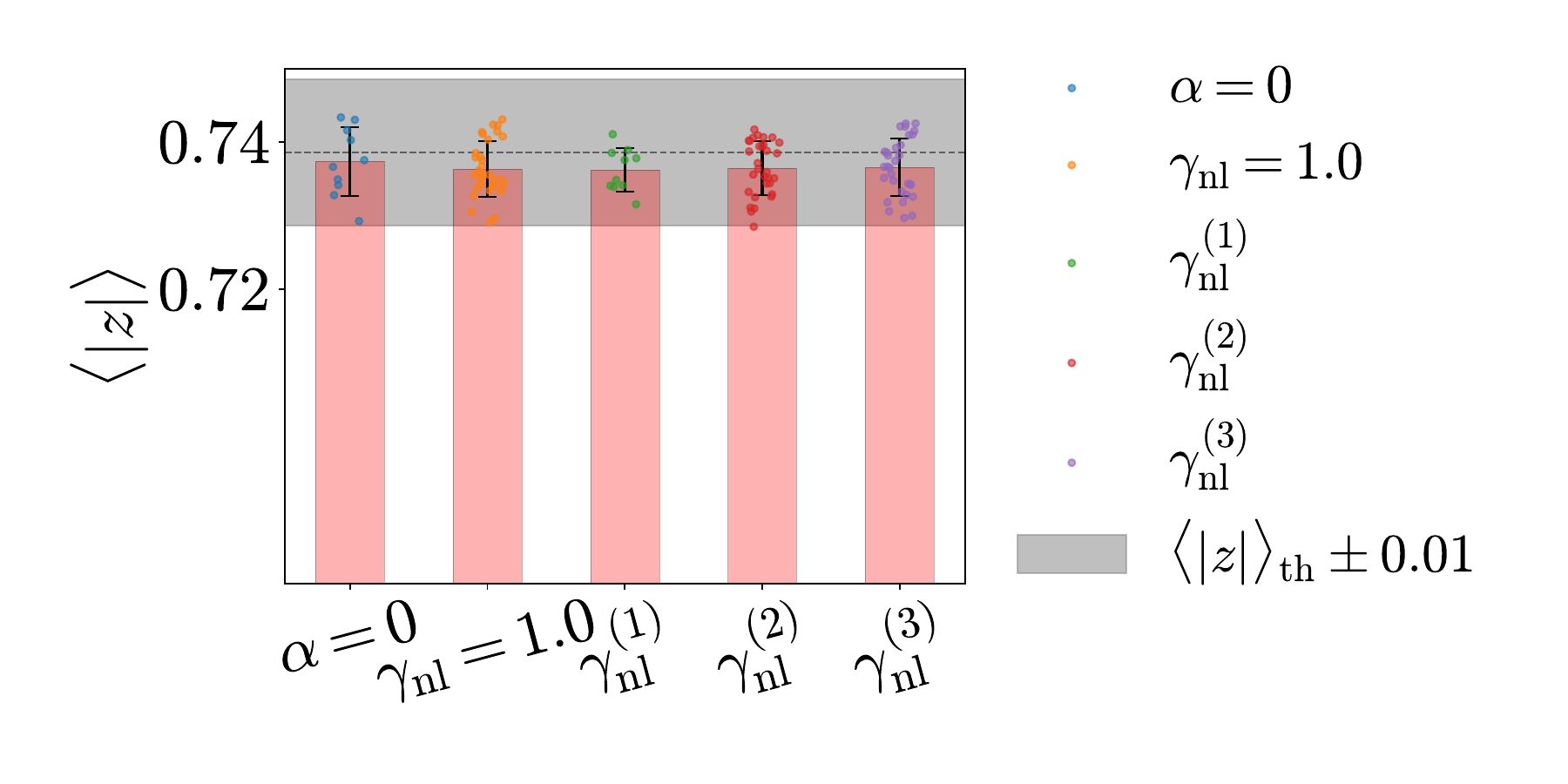}
\caption{Mean complex spacing ratio $\langle|z|\rangle$ for the five cases of nonlocal losses. Bars denote the average $\langle|z|\rangle$ for each case, while the scattered points show individual data points. The first two cases correspond to the all-to-all correlation: $\alpha=0$ (scanning $\gamma_{\text{nl}}$) and $\gamma_{\text{nl}}=1.0$ (scanning $\alpha$); the remaining three are the truncated ranges $\gamma_{\text{nl}}^{(1)}$, $\gamma_{\text{nl}}^{(2)}$, and $\gamma_{\text{nl}}^{(3)}$. The gray shaded area and the black dashed line mark the asymptotic GinUE value $\langle|z|\rangle_{\mathrm{th}}$ with its fluctuation range, confirming that all data points remain consistent with the GinUE-like statistics.}
\label{fig:nonlocal_decay}
\end{figure}

Figure~\ref{fig:nonlocal_decay} summarizes $\langle|z|\rangle$ across all five finite-decay and truncated nonlocal configurations: untruncated power-law decay scanning $\gamma_{\mathrm{nl}}\in[0.1,1.0]$ at $\alpha=0$, and untruncated decay scanning $\alpha\in[0,3]$ at $\gamma_{\mathrm{nl}}=1.0$ and the three truncated ranges $\gamma_{\text{nl}}^{(1)}$, $\gamma_{\text{nl}}^{(2)}$, and $\gamma_{\text{nl}}^{(3)}$. In every case, $\langle|z|\rangle$ remains squarely within the GinUE-like statistics throughout the parameter range studied. This robustness follows directly from the competition picture in Sec.~\ref{sec:pauli}, as correlated nonlocal losses affect spectral statistics only through off-diagonal coupling, as shown by Eq.~\eqref{eq:nonlocal-diag}: losses preserve the diagonal block spacing of uniform damping, and the overlap induced by increasing off-diagonal coupling remains limited. To confirm this, we compute the off-diagonal coupling spread $\Delta$ in the $(n_I-n_z)$ degenerate space for two cases: $\alpha+d=1$ with $\gamma_{\text{nl}}\in[0.1,1.0]$, and $\gamma_{\text{nl}}=1.0$ with $\alpha\in[0,3]$. Table~\ref{tab:delta-nonlocal} shows that for all $\gamma_{\text{nl}},\alpha$ considered, $\Delta$ is significantly smaller than in the all-to-all limit with $\alpha+d=0$. Thus, nonlocal losses do not alter the GinUE-like statistics established by uniform damping.

\subsection{Collective limit}
\label{sec:collective}
\begin{figure}[H]
\centering
\includegraphics[width=\columnwidth]{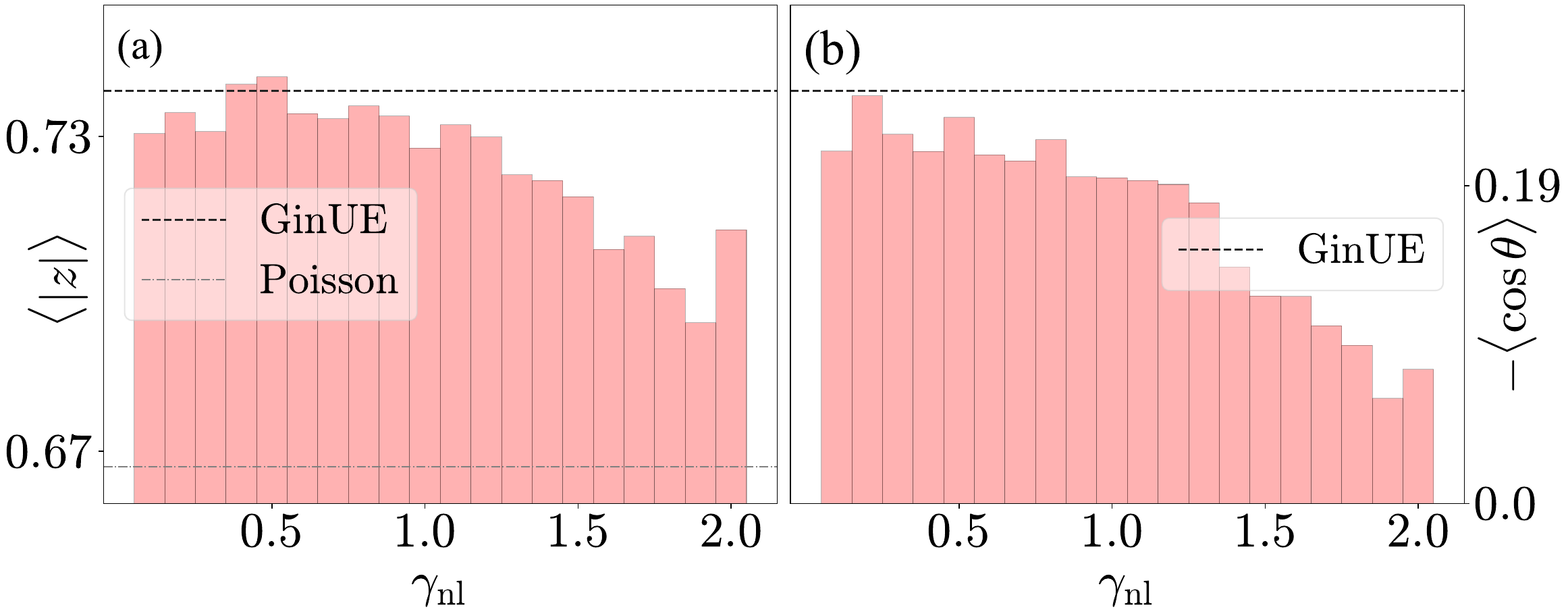}
\caption{(a) $\langle|z|\rangle$ and (b) $-\langle\cos\theta\rangle$ as functions of $\gamma_{\text{nl}}$ in the all-to-all limit ($\alpha+d=0$). The horizontal dashed lines mark the asymptotic GinUE values.}
\label{fig:all-to-all_nodecay}
\end{figure}

Removing spatial decay completely ($\alpha+d=0$) induces a qualitative transition at $\gamma_{\text{nl}}=\gamma_{\text{l}}$, which we term the collective limit (case 4 of Sec.~\ref{sec:cases}). Figure~\ref{fig:all-to-all_nodecay} shows a pronounced crossover from GinUE-like to Poisson-like statistics as $\gamma_{\text{nl}}$ increases. This crossover agrees with the excessive-overlap regime. In the $(n_I-n_z)$ degenerate space, $\Delta$ is computed for $\gamma_{\text{nl}}\in[0.1,1.9]$; at $\gamma_{\text{nl}}=\gamma_{\text{l}}$, $\mathcal{P}_s$ symmetry renders the $(n_I-n_z)$ labels no longer applicable, invalidating the Pauli-string analysis. Table~\ref{tab:delta-nonlocal} shows $\Delta$ growing rapidly as $\gamma_{\text{nl}}\to\gamma_{\text{l}}$, exceeding the largest finite-decay spread and confirming the excessive-overlap regime. 

\begin{figure}[t]
\centering
\includegraphics[width=\columnwidth]{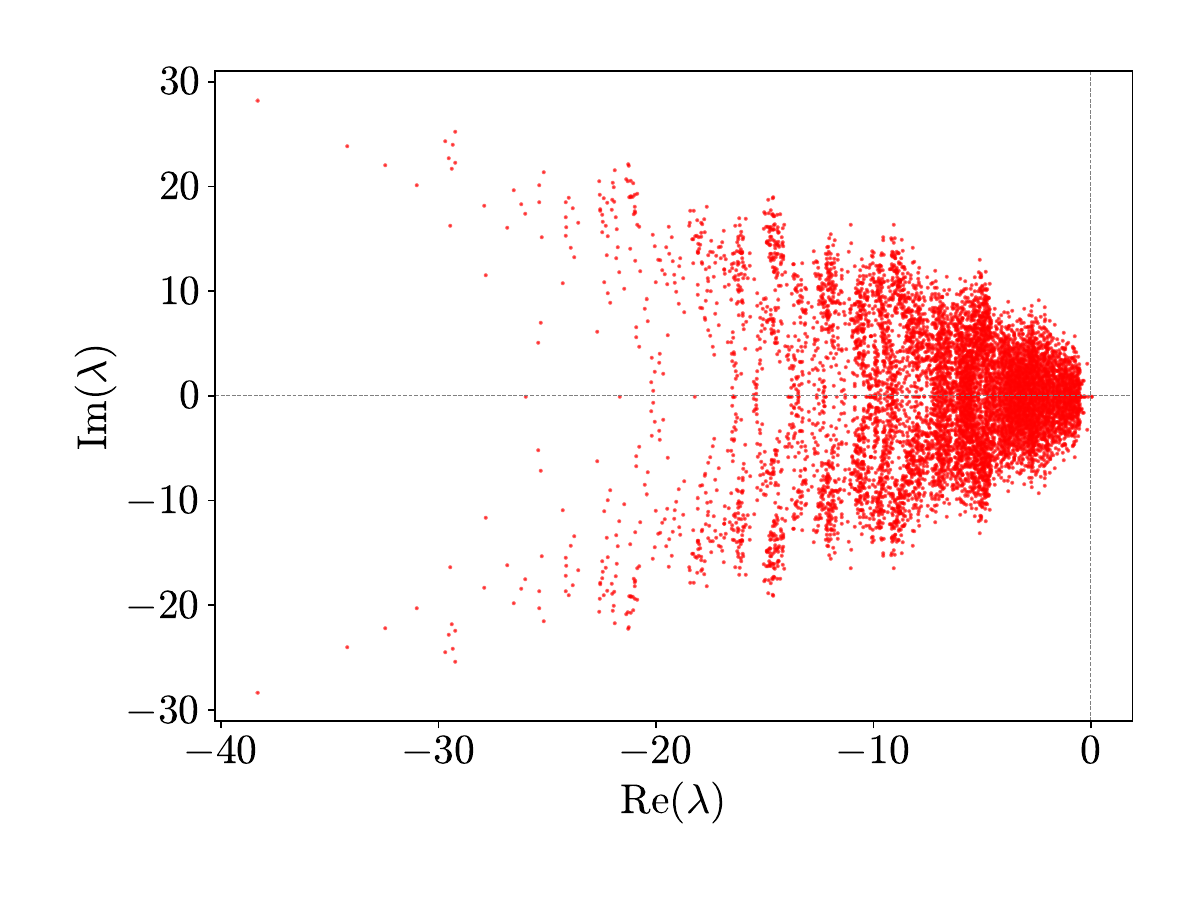}
\caption{Eigenvalue distribution of the Liouvillian in the all-to-all limit, showing the separation into fast and slow decay modes.}
\label{fig:eigvals-all-to-all_nodecay}
\end{figure}

The collective limit also admits a complementary interpretation in the collective-spin basis. At the collective point $\gamma_{\text{nl}}=\gamma_{\text{l}}$, the Kossakowski matrix $K$ collapses to rank 1 with collective operator:
\begin{align}
    \mathcal{D}(\rho) &=\gamma_{\text{l}}\Big(L\rho L^{\dagger}
        -\frac{1}{2}\{L^{\dagger}L, \rho\}\Big),
\end{align}
where $L =\sum_i{\sigma_i^-}$. In the collective-spin basis $\{\ket{S,m}\rangle\}$, the jump operator takes the form $L=S_x-iS_y$, so that $L^{\dagger}L=S^2-S_z^2+S_z$. In vectorized form, the collective dissipator reads
\begin{align}
    \mathbb{D} &= \gamma_{\text{l}}
        \Big(L^* \otimes L
        -\frac{1}{2}
            (\mathds{I}\otimes (L^{\dagger}L)
        +(L^{\dagger}L)^T \otimes\mathds{I})\Big),
\label{eq:collective-vectorized}
\end{align}
where $\mathbb{D}$ exhibits a diagonal structure, while the jump term $L^*\otimes L$ couples $\ket{S,S',m,m'}\rangle$ to $\ket{S,S',m-1,m'-1}$. The eigenvalues of $\mathbb{D}$ are therefore fully determined by the quantum numbers $S$ and $m$:
\begin{align}
    \lambda_{S,S',m,m'}=-\frac{\gamma_{\text{l}}}{2}
        \big(&S(S+1)+S'(S'+1)\nonumber\\
    &-m(m-1)-m'(m'-1)\big).
\label{eq:collective-eigs}
\end{align}
Then the spectrum of the collective dissipator splits into independent sequences labeled by the quantum numbers $(S,S')$ of the uncoupled blocks. In the dissipation-dominated regime, this sector structure underlies the Poisson statistics. The spectrum decomposes into fast and slow decay modes: eigenvalues at large $S$ exhibit a much more negative real part, $\operatorname{Re}(\lambda)\sim-\gamma_{\text{l}}N^2/4$, corresponding to fast relaxation, whereas modes in the other subspaces decay at rates set by the Hamiltonian. Figure~\ref{fig:eigvals-all-to-all_nodecay} confirms this separation.

\begin{table}[t]
\centering
\caption{Off-diagonal coupling spread $\Delta$ for nonlocal losses. (a) Finite decay rate with $\alpha+d=1$, varying $\gamma_{\text{nl}}\in[0.1,1.0]$; (b) finite decay rate with $\gamma_{\text{nl}}=1.0$, varying $\alpha\in[0,3.0]$; (c) all-to-all limit ($\alpha+d=0$), varying $\gamma_{\text{nl}}\in[0.1,1.9]$. All values are rounded to two decimal places.}
\label{tab:delta-nonlocal}
\setlength{\tabcolsep}{3pt}
\begin{tabular}{c|ccccccc}
\toprule
(a) $\gamma_{\text{nl}}$ & 0.1 & 0.2 & 0.3 & 0.5 & 0.7 & 0.9 & 1.0\\
$\Delta$ & 4.25 & 4.44 & 4.90 & 5.96 & 7.40 & 9.16 & 10.09\\
\midrule
(b) $\alpha$ & 0.0 & 0.5 & 1.0 & 1.5 & 2.0 & 2.5 & 3.0\\
$\Delta$ & 10.09 & 9.04 & 8.61 & 8.38 & 8.26 & 8.19 & 8.15\\
\midrule
(c) $\gamma_{\text{nl}}$ & 0.1 & 0.3 & 0.5 & 0.9 & 1.3 & 1.7 & 1.9\\
$\Delta$ & 4.34 & 6.02 & 8.99 & 15.58 & 22.46 & 29.45 & 32.96\\
\bottomrule
\end{tabular}
\end{table}

\section{Spatial symmetry as a control knob}
\label{sec:symmetry}

Since a single channel can drive the Liouvillian to GinUE-like statistics regardless of spatial symmetry (Sec.~\ref{sec:independent}), we proceed in this section by adding such a local perturbation on top of a dissipative background to probe the role of spatial symmetry: pumping introduces additional sub-block gaps $\delta_{\rm{sub}}=\gamma_{\text{s}}^+/2$, and its position determines the remaining symmetry constraints and allowed off-diagonal coupling. We compare this response on uniform and collective backgrounds with distinct initial spectral statistics. Table~\ref{tab:sym} summarizes the cases with backgrounds, preserved symmetries, diagonal spacings, and spectral statistics discussed in this section.

\begin{table*}[t]
\centering
\caption{Summary of the pump-on-background regimes discussed in this section. $0.2$ and $2.0$ denote the weak ($\gamma_{\text{l}}=0.2$) and strong ($\gamma_{\text{l}}=2.0$) uniform damping background, respectively; ``Uni'' and ``Col'' denote uniform damping and collective background. ``C'' and ``G'' denote central and generic sites, respectively. {For the generic pumping on the strong background, there is a transient dip caused by symmetry breaking.}}
\label{tab:sym}
\footnotesize
\renewcommand{\arraystretch}{1.25}
\begin{tabular*}{\textwidth}{@{\extracolsep{\fill}}lllll}
\toprule
Background & Symmetry & Diagonal spacing & Spectral statistics & Location\\
\midrule

\makecell[l]{Uni + $\sigma_k^+$}
    & $\mathcal{P}_w$ (C) 
    & $\gamma_{\text{s}}^+/2$
    & \makecell[l]{
        C: Poisson $\to$ GinUE ($0.2$) \\
        C: GinUE ($2.0$)\\
        G: Poisson $\to$ GinUE ($0.2$)\\
        {G: transient dip $\to$ GinUE ($2.0$)}
      }
    & Sec.~\ref{sec:symmetry}, Fig.~\ref{fig:single+background}\\[2pt]
\addlinespace[3pt]

\makecell[l]{Col + $\sigma_k^+$}
    & $\mathcal{P}_s$ (C) 
    & $\gamma_{\text{s}}^+/2$
    & \makecell[l]{C: gradual Poisson \(\to\) GinUE
         \\ G: gradual Poisson \(\to\) GinUE}
    & Sec.~\ref{sec:symmetry}, Fig.~\ref{fig:single+all-to-all_nodecay}\\

\bottomrule
\end{tabular*}
\end{table*}

\begin{figure*}[t]
\centering
\includegraphics[height=7.5cm]{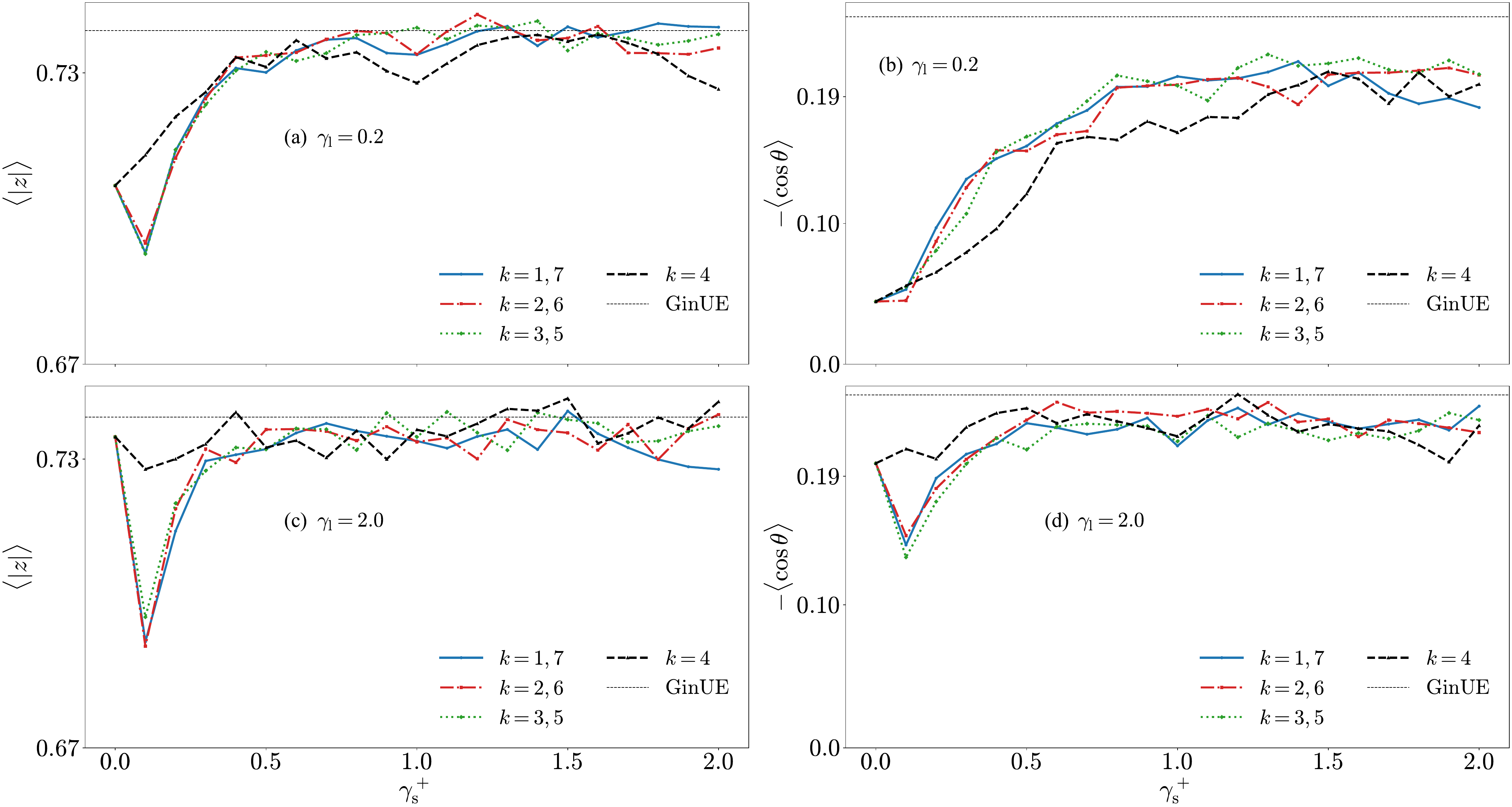}
\caption{Complex spacing statistics versus single-site pump strength $\gamma_{\text{s}}^+$ on (a,b) a weak uniform-damping background ($\gamma_{\text{l}}=0.2$) and (c,d) a strong background ($\gamma_{\text{l}}=2.0$), for generic and central pump sites. Left column shows $\langle|z|\rangle$ and right column shows $-\langle\cos\theta\rangle$. Horizontal dashed lines mark the asymptotic GinUE values.}
\label{fig:single+background}
\end{figure*}

\subsection{Single-site pumping on backgrounds}

On a weak uniform-damping background ($\gamma_{\text{l}}=0.2$), which is initially Poisson-like, pumping at both a central site ($k=4$) and generic sites drives a Poisson-GinUE crossover. {On the strong background ($\gamma_{\text{l}}=2.0$), which is GinUE-like, the response depends on the pump position: central pumping preserves the $\mathcal{P}_w$ symmetry and the spectrum remains in the GinUE-like statistics, whereas generic pumping breaks the symmetry and, upon introducing the pump, produces a transient dip as $\gamma_{\text{s}}^+$ increases (Fig.~\ref{fig:single+background}).}

\begin{figure}[t]
\centering
\includegraphics[width=\columnwidth]{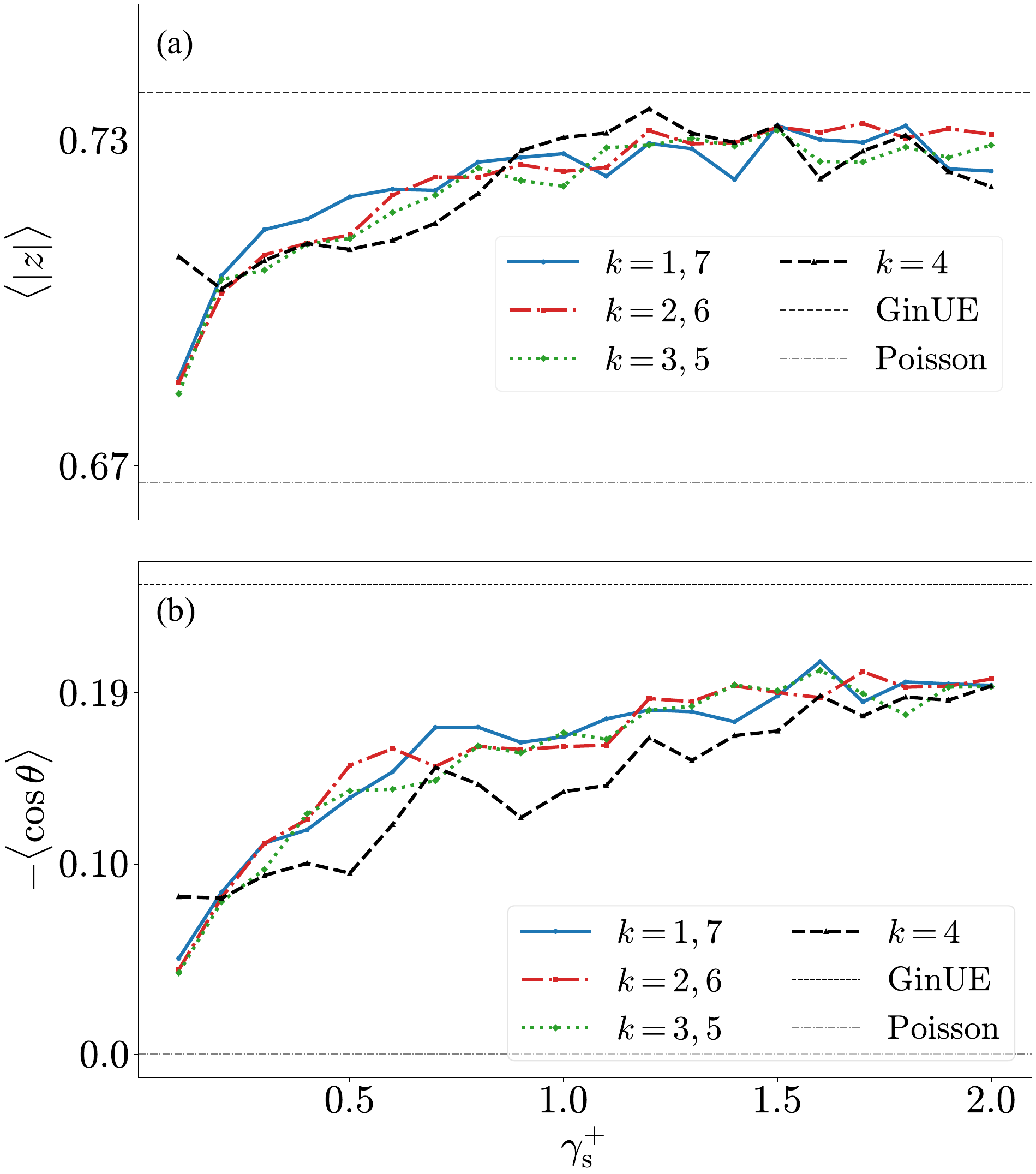}
\caption{(a) $\langle|z|\rangle$ and (b) $-\langle\cos\theta\rangle$ as functions of the pump strength $\gamma_{\text{s}}^+$, for a single-site pump added to the collective background. The Poisson-like statistics at small $\gamma_{\text{s}}^+$ contrast with the response to single-site pumping on a strong uniform background.}
\label{fig:single+all-to-all_nodecay}
\end{figure}

On the collective background ($\alpha+d=0$, $\gamma_{\text{nl}}=\gamma_{\text{l}}=2.0$), the spectrum lies in the Poisson-like regime. Figure~\ref{fig:single+all-to-all_nodecay} shows that the Poisson-like statistics is robust against weak symmetry breaking: whether the pump breaks or preserves $\mathcal{P}_s$ symmetry, it gradually drives a Poisson-GinUE crossover as $\gamma_{\text{s}}^+$ increases. In contrast to the uniform background, where a small symmetry-breaking perturbation immediately induces a dip, the gradual crossover on the collective background highlights its symmetry-robust absence of strong spectral correlations.

\subsection{Symmetry-controlled spectral statistics}

The competition picture provides a unified interpretation of both responses.
On a weak uniform-damping background, the dissipator produces a degenerate diagonal structure with small gaps. A weak single-site pump splits each degenerate block into subspaces within this structure, and the pump-induced gaps grow for central and generic sites alike. The generic site differs in that the broken $\mathcal{P}_w$ symmetry introduces additional off-diagonal coupling. As the gaps increase, the overlaps from the off-diagonal coupling weaken, giving rise to GinUE-like statistics; for a fixed background, single-site pumping thus drives a Poisson-GinUE crossover in both cases [Fig.~\ref{fig:single+background}(a,b)].

{On a strong uniform-damping background, the transient dip of generic pumping originates from the change in the statistical sectors when $\mathcal P_w$ is broken, while central pumping preserves $\mathcal P_w$. At weak pumping the statistics is the superposition of nearly independent symmetry sectors, and the increasing pumping breaks the independence. We also consider this from the competition picture. For the central site, the gaps and off-diagonal coupling render the spectrum chaotic initially. Its preserved $\mathcal{P}_w$ symmetry suppresses the off-diagonal coupling, so the spectrum retains GinUE-like statistics throughout [Fig.~\ref{fig:single+background}(c,d)]. For generic pumping, the trend returns toward GinUE-like statistics as $\gamma_{\text{s}}^+$ increases, consistent with the decreasing $\Delta$.}

On the collective background, the spectrum already lies in the excessive-overlap regime when the pump is introduced. Pumping at generic sites breaks the $\mathcal{P}_s$ symmetry, opening additional parity-allowed coupling channels, whereas pumping at the central site preserves $\mathcal{P}_s$. Central pumping effectively weakens the background off-diagonal coupling; meanwhile, the pump introduces an $n_k$-subspace diagonal structure with initially small gaps for both site positions. This drives the spectrum into the excessive-overlap regime, so that the statistics remain Poisson-like. As the pump strength increases, the gaps grow in both cases, while the pump-induced off-diagonal coupling grows more slowly (as evidenced by the nearly constant $\Delta$). Consequently, once the overlap becomes sufficiently limited, a Poisson-GinUE crossover emerges (Fig.~\ref{fig:single+all-to-all_nodecay}).

We further quantify these trends using the spread $\Delta$. For the strong uniform background, we compute $\Delta$ in the degenerate subspace $(n_I-n_z)$. For the collective background, the block label no longer provides a natural decomposition: correlated nonlocal losses introduce nonzero inter-block coupling between $(n_I-n_z)$ blocks, and central pumping preserves $\mathcal{P}_s$, which leaves the $(n_I-n_z)$ labels no longer applicable. We therefore evaluate $\Delta$ in the $n_k\in\{I,x/y,z\}$ subspace for central pumping and in the $(n_I-n_z,n_k)$ subspace for generic pumping. Table~\ref{tab:delta-pump} shows that, on the strong uniform background, $\Delta$ decreases with increasing pump strength, and the decrease is slower for generic than for central pumping. The generic pumping spread is slightly larger than the central-pumping spread at small pump strength. On the collective background, the $\mathcal{P}_s$ symmetry of central pumping strongly constrains $\Delta$ of the background, whereas for generic pumping $\Delta$ remains essentially constant. Nevertheless, the preserved $\mathcal{P}_s$ renders the $(n_I-n_z)$ labels no longer applicable while central pumping introduces $n_k$ subspaces with small gaps. Both cases lie in the excessive-overlap regime; as the pump strength grows, the pump-induced gaps increase and the excessive overlap weakens, so that pumping drives the Liouvillian back into the chaotic regime. These observations support the competition picture.

\begin{table}[t]
\centering
\caption{$\Delta$ for single-site pumping at a generic site ($k=1$) and the central site ($k=4$), with $N=7$. (a) Strong uniform damping background ($\gamma_{\text{l}}=2.0$); (b) collective background ($\alpha+d=0$, $\gamma_{\text{l}}=\gamma_{\text{nl}}=2.0$). Values are rounded to two decimal places. For the collective background, $\Delta$ is evaluated in the symmetry-adapted subspaces described in the text.}
\label{tab:delta-pump}
\setlength{\tabcolsep}{4pt}
\begin{tabular}{c|ccccccc}
\toprule
(a) $\gamma_{\text{s}}^+$ & 0.1 & 0.2 & 0.4 & 0.7 & 1.0 & 1.5 & 2.0\\
$\Delta(k=1)$ & 4.10 & 4.07 & 4.02 & 3.94 & 3.85 & 3.70 & 3.62\\
$\Delta(k=4)$ & 4.07 & 4.00 & 3.88 & 3.71 & 3.56 & 3.29 & 3.00\\
\midrule
(b) $\gamma_{\text{s}}^+$ & 0.1 & 0.3 & 0.5 & 0.9 & 1.3 & 1.7 & 2.0\\
$\Delta(k=1)$ & 35.34 & 35.34 & 35.34 & 35.34 & 35.35 & 35.37 & 35.38\\
$\Delta(k=4)$ & 16.55 & 16.49 & 16.44 & 16.35 & 16.28 & 16.24 & 16.23\\
\bottomrule
\end{tabular}
\end{table}

\section{Generality of the dissipation mechanism}
\label{sec:generality}

\begin{figure*}
\centering
\includegraphics[height=9.5cm]{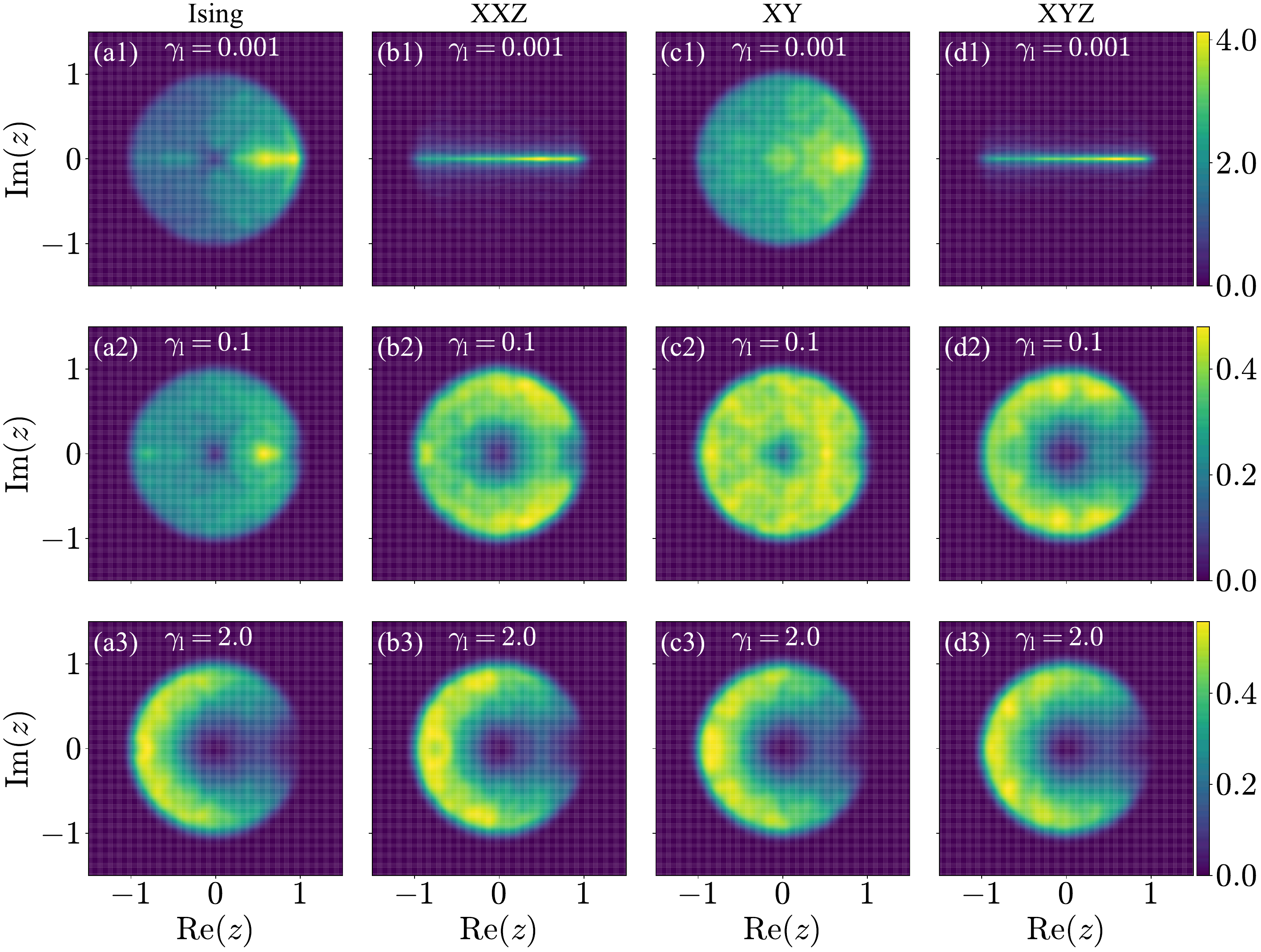}
\caption{CSR distribution for the four models considered in the generality test. (a) Mixed-field Ising (integrable regime), (b) XXZ with transverse field, (c) XY with tilted field, (d) XYZ with transverse field. Each panel shows three rows corresponding to $\gamma_{\text{l}}=0.001$, $0.1$, and $2.0$ (from top to bottom). As the damping strength increases, all four models evolve toward the radial and angular suppression characteristic of the GinUE.}
\label{fig:generality}
\end{figure*}

Having established the dissipative mechanism that drives the mixed-field Ising model into the GinUE-like statistics, we now test its generality by applying uniform damping to several other spin chains. For each model, we show the distribution of complex spacing ratios at three representative damping strengths, $\gamma_{\text{l}}=0.001,0.1,2.0$, for a fixed system size $N=8$. As a direct test of the dissipator-dominated behavior, we first revisit the mixed-field Ising model in its integrable regime. As shown in Fig.~\ref{fig:generality}, increasing the damping strength drives the spectral statistics into the GinUE-like statistics.

We next extend this test to a family of Heisenberg spin chains. The general XXZ Hamiltonian reads
\begin{align}
    H_{\text{XXZ}} &=-\sum_{i=1}^{N-1}{\big(J_x\sigma_i^x \sigma_{i+1}^x
        +J_y\sigma_i^y \sigma_{i+1}^y
        +J_z\sigma_i^z \sigma_{i+1}^z\big)}.
\end{align}
To break $U(1)$ symmetry, we introduce a uniform transverse field,
\begin{align}
    H = H_{\text{XXZ}} + h_x \sum_{i=1}^{N} \sigma_i^x,
\end{align}
where $J_x$ and $J_y$ are the nearest-neighbor exchange couplings and $J_z$ is the Ising anisotropy. We set $J_x=J_y=1$, $J_z=2.0$, and $h_x=0.8$. For the isolated system, which conserves global spin-inversion ($\mathds{Z}_2$) and $P_x$ symmetries, we restrict the LSR to the $(\mathds{Z}_2,P_x)=(1,1)$ subspace. The mean level spacing ratio of the isolated model at $N=8$ is $\langle r\rangle=0.4983$. Under uniform damping at $\gamma_{\text{l}}=2.0$, clear chaotic signatures emerge in the Liouvillian spectrum, as shown in Fig.~\ref{fig:generality}.

As a further test, we consider the non-integrable XY model with a magnetic field~\cite{NevelingOsterloh2025},
\begin{align}
    H_{\text{XY}} &= -\sum_{i=1}^{N-1} \big( J_x \sigma_i^x \sigma_{i+1}^x + J_y \sigma_i^y \sigma_{i+1}^y \big) \nonumber\\
        &\qquad-\sum_{i=1}^{N} \big( h_z \sigma_i^z + h_x \sigma_i^x \big),
\end{align}
with $J_x = 0.75$, $J_y = 0.25$, $h_z = 0.5$, and $h_x = 0.1$. The nonzero in-plane field $h_x$ breaks the integrability of the XY model and drives the Hamiltonian spectrum into the chaotic regime. As shown in Fig.~\ref{fig:generality}, the Liouvillian exhibits GinUE-like statistics at $\gamma_{\text{l}}=2.0$, whereas the isolated system has a mean LSR $\langle r\rangle=0.4193$, clearly deviating from GOE at this system size. 

Finally, we consider the anisotropic Heisenberg chain---the XYZ model in a transverse field:
\begin{align}
    H_{\text{XYZ}} &=\sum_{i=1}^{N-1}{\Big(J_x\sigma_i^x\sigma_{i+1}^x
        +J_y\sigma_i^y\sigma_{i+1}^y +J_z\sigma_i^z\sigma_{i+1}^z\Big)}\nonumber\\
    &\quad+\sum_{i=1}^N{h_x\sigma_i^x},
\end{align}
with $J_x=0.8$, $J_y=1.2$, $J_z=0.2$, and $h_x=0.4$. This model conserves $\mathds{Z}_2$ and $P_x$ symmetry, and we compute the LSR in the $(\mathds{Z}_2,P_x)=(1,1)$ subspace. Uniform damping likewise drives the Liouvillian into the GinUE-like statistics (see Fig.~\ref{fig:generality}), whereas the isolated Hamiltonian has $\langle r\rangle=0.4731$.

We further test two cases of correlated nonlocal losses on the four models: all-to-all correlation with power-law decay ($\alpha+d=1$) and the all-to-all limit ($\alpha+d=0$). Poisson-like statistics appear when the collective dissipation dominates over the Hamiltonian at the accessible system sizes. At $\gamma_{\text{l}}=2.0$, deviations remain in some models (see Table~\ref{tab:generality_nonlocal}). {We note that our competition picture focuses on the dissipator and neglects a detailed analysis of the Hamiltonian. In the spin-chain models considered here, the anisotropic XX-YY couples states with different $(S,S',m,m')$. Consequently, in some models the Hamiltonian contribution causes deviation from Poisson-like statistics in the collective limit.}

\begin{table}[t]
    \centering
    \vspace{2mm}
    \caption{Nonlocal-loss spectral statistics for four spin models in Sec.~\ref{sec:generality} with $N=7$. Each entry gives $(\langle|z|\rangle,-\langle\cos\theta\rangle)$. For $\alpha+d=1$, the upper and lower entries correspond to $\gamma_{\text{nl}}=0.1$ and $1.0$, respectively. For $\alpha+d=0$, the upper and lower entries correspond to $\gamma_{\text{nl}}=0.1$ and $2.0$, respectively. All values are rounded to two decimal places.}
    \label{tab:generality_nonlocal}
    \setlength{\tabcolsep}{3pt}
    \begin{tabular}{c|cccc}
    \hline
    \quad & Ising & XXZ & XY & XYZ \\
    \hline
    $\alpha+d=1$
        & \makecell[l]{$(0.74,0.22)$\\$(0.74,0.24)$}
        & \makecell[l]{$(0.73,0.21)$\\$(0.73,0.20)$}
        & \makecell[l]{$(0.74,0.21)$\\$(0.73,0.21)$}
        & \makecell[l]{$(0.73,0.22)$\\$(0.73,0.22)$} \\
    \hline
    $\alpha+d=0$
        & \makecell[l]{$(0.74,0.22)$\\$(0.70,0.08)$}
        & \makecell[l]{$(0.73,0.21)$\\$(0.67,0.01)$}
        & \makecell[l]{$(0.73,0.21)$\\$(0.71,0.14)$}
        & \makecell[l]{$(0.73,0.22)$\\$(0.71,0.05)$} \\
    \hline
    \end{tabular}
\end{table}

These four cases therefore confirm the generality of the mechanism: dissipation can drive the Liouvillian spectrum into the chaotic regime even when the isolated Hamiltonian is integrable or clearly deviates from GOE statistics. 

\section{Conclusion and outlook}
\label{sec:conclusion}

We have investigated how the spatial structure of dissipation shapes Liouvillian spectral statistics in open spin-$1/2$ chains. In the Pauli-string basis, we establish a competition picture for the chaotic mechanism, in which the diagonal gaps $\delta_{\rm{diag}}$ generated by local dissipation compete with the off-diagonal coupling that hybridizes the blocks. The spectral spread $\Delta$ provides a quantitative measure of this off-diagonal coupling. 

In the independent limit, strengthening uniform damping drives the Liouvillian toward GinUE-like statistics. The convergence toward GinUE-like statistics of both single-site damping and pumping indicates that spatial symmetry does not alter this mechanism. Correlated nonlocal losses with finite power-law decay and the truncation ranges studied preserve GinUE-like statistics. By contrast, the all-to-all limit produces a GinUE-Poisson crossover. We provided complementary interpretations of Poisson-like statistics from the collective operator and competition picture perspectives. 

Adding a single-site pump to a dissipative background reveals how spatial symmetry shapes its spectral response. {For the uniform background, breaking spatial reflection symmetry induces a transient dip,} whereas the collective background exhibits symmetry-robust absence of strong spectral correlations under weak perturbation. The contrasting responses are consistent with symmetry constraints on the diagonal structure and the effective off-diagonal coupling. Tests across several spin models are consistent with these findings, supporting the generality of the dissipation mechanism. 

We conclude by noting several points that remain undiscussed. First, our generality tests are limited to spin models without $U(1)$ or other symmetries; a systematic Hamiltonian analysis would clarify how off-diagonal coupling and symmetries control dissipation-induced chaotic signature and how the dissipator affects the Liouvillian spectrum when the Hamiltonian dominates. Second, extending spatial symmetry to translation symmetry, which can be preserved or broken independently at the Hamiltonian and Liouvillian levels, would sharpen the link between Liouvillian and Hamiltonian chaos. Finally, our results are finite-size; the thermodynamic limit, particularly the crossover behavior, deserves further investigation. 

\begin{acknowledgments}
This work was supported in part by the National Natural Science Foundation of China (Grants No. 12204405 and No. 12305049) and the Yunnan Fundamental Research Project (Grants No. 202301AT070108 and No. 202401AW070005). D.W. acknowledges support from the Singapore Ministry of Education (Grant No. \mbox{MOE-T2EP50123-0017}) and the Centre for Quantum Technologies (Grant No. CQT\_SUTD\_2025\_01).
\end{acknowledgments}

\section*{Data Availability}
All data are available from the authors upon reasonable
request.

\section*{Conflicts of Interest}
Authors declare no conflicts of interest.

\bibliography{ref3}
\end{document}